\documentclass[aps, pra, twocolumn, notitlepage, 10pt, superscriptaddress, floatfix
]{revtex4-2}

\usepackage{amssymb,latexsym,amsmath}
\usepackage{booktabs}
\usepackage{bm}
\usepackage{amssymb,amsmath}
\usepackage{graphicx,xcolor}
\usepackage[titletoc, title]{appendix}
\usepackage[caption=false,lofdepth,lotdepth]{subfig}
\usepackage{hyperref} 
\usepackage{soul}
\hypersetup{%
	pdfpagemode=FullScreen,
	pdfstartpage=1,
	pdfmenubar=true,
	pdftoolbar=true,
	colorlinks = true,
	linkcolor=blue,
	citecolor=blue,
	urlcolor=blue,
	bookmarksopen=false
}

\definecolor{lightgrey}{rgb}{0.8, 0.8, 0.8}
\definecolor{darkgreen}{rgb}{0.00,0.55,0.00}
\definecolor{remark}{rgb}{0.0, 0.5, 0.69}

\newcommand{\remark}[1]{\textcolor{remark}{#1}}
\newcommand{\revisionK}[1]{\textcolor{darkgreen}{#1}}
\renewcommand{\skip}[1]{\textcolor{lightgrey}{#1}}

\begin{document}

\title{Collective excitations of ultralight dark matter cores with attractive self-interaction \\in a baryonic environment}


\author{A.~Chaika}
\affiliation{Department of Physics, Taras Shevchenko National University of Kyiv, 64/13, Volodymyrska Street, Kyiv 01601, Ukraine}
\author{K. Korshynska}
\affiliation{Fundamentale Physik für Metrologie FPM, Physikalisch-Technische Bundesanstalt PTB, Bundesallee 100, 38116 Braunschweig, Germany}
\affiliation{Institut für Mathematische Physik, Technische Universität Braunschweig, Mendelssohnstraße 3, 38106 Braunschweig, Germany}
\author{L.~Salasnich}
\affiliation{Dipartimento di Fisica e Astronomia Galileo Galilei,
Universit\'a di Padova,
Via Marzolo 8, 35131 Padova, Italy}

\author{A.~I.~Yakimenko}
\affiliation{Department of Industrial Engineering, University of Padova, Via Gradenigo 6/a, Padova, 35131, Italy}
\affiliation{Department of Physics, Taras Shevchenko National University of Kyiv, 64/13, Volodymyrska Street, Kyiv 01601, Ukraine}

	\date{\today}

\date{\today}

\begin{abstract}
Attractive self-interactions limit the mass of solitonic cores in ultralight dark matter, and baryons at galactic centers lower this limit. We compute the collective excitations of such cores by solving the Bogoliubov-de~Gennes equations self-consistently with the gravitational response, for cores embedded in a static Plummer potential and in its point-mass limit, and compare the spectra with variational estimates. The breathing-mode frequency vanishes at the baryon-shifted collapse threshold. Baryons lift the zero-frequency dipole mode of an isolated core; for a point-like mass, its frequency is set by the baryonic mass and the central density of the core.
\end{abstract}

\maketitle
\section{Introduction}

The nature of dark matter (DM) remains unknown, although DM plays a central role in cosmology, astrophysics and particle physics. Among the viable candidates, we focus on ultralight dark matter (ULDM), which assumes that DM consists of bosons with masses $10^{-24}\lesssim m\lesssim10^{-18}$~eV$/c^2$~\cite{ferreira2021ultra,Schive_2026,chavanis2025review}. ULDM is expected to form coherent solitonic cores at the centers of galaxies~\cite{Schive_2026,chavanis2025review}. The structure of these cores can be inferred from astrophysical observations and used to probe the boson mass and self-interaction~\cite{hui2017ultralight,schive2014corehalo,ferreira2021ultra,eberhardt2025}.

The simplest ULDM model has no local self-interaction and is usually referred to as fuzzy dark matter (FDM)~\cite{Schive_2026}. In FDM, quantum pressure supports the core against gravity. A short-range self-interaction adds a local nonlinear term and turns the Schr\"odinger--Poisson equations into the Gross--Pitaevskii--Poisson (GPP) equations~\cite{chavanis2011mr1,chavanis2014self}. Repulsive interaction supports stable solitons and vortices~\cite{nambo2023nonrelativistic,nikolaieva2023}, whereas attractive interaction, expected for axion-like particles~\cite{marsh2016axion}, reinforces gravity. Self-interaction alters the core profile; for attractive interaction, which we assume from now on, it can improve fits to the stellar kinematics of dwarf spheroidal galaxies~\cite{korshynska2026velocity,zhao2026leo}.

Gravity and attractive self-interaction together set a maximum soliton mass that quantum pressure can support~\cite{chavanis2011mr1,chavanis2011mr2,Chavanis2016Collapse}, as in laboratory condensates with attractive interactions~\cite{ueda1998macroscopic,donley2001dynamics}. In simulations, cores above this critical mass form dense or collapsed objects~\cite{Mocz2023,painter2024attractive}. As the core approaches the collapse limit, the restoring force against radial compression weakens and the breathing frequency falls~\cite{Chavanis2016Collapse,ueda1998macroscopic}. The spectrum of collective modes can therefore reveal how close a core is to collapse, and it can also have observable effects. Core oscillations can heat central star clusters, with an efficiency that depends on the ratio of the oscillation period to the dynamical time of the cluster~\cite{marsh2019eridanus,chiang2021soliton}. Interference with excited states can drive core oscillations and a random walk, displacing objects near the galactic center~\cite{li2021oscillations,duttachowdhury2021random}. Dipole oscillations can also affect the motion of black holes within the core~\cite{boey2024dynamical,palomares2025black,zhang2026stone}, and the oscillation frequencies themselves can help to distinguish the effects of the boson mass and the self-interaction strength~\cite{Indjin2024Oscillations}.

Baryons additionally compress the core~\cite{Bar2019BaryonicPotentials,berman2020axionic,DaviesMocz2020BlackHole,veltmaat2020baryon,tan2025diversity}, which makes its stability sensitive to the baryonic environment. In particular, the gravity of stars and black holes lowers the maximum soliton mass~\cite{chavanis2019mass,eby2018stability,alvarez2026equilibrium,banik2026boson}, so a ULDM core may be closer to collapse than isolated-core models suggest. Previous calculations of collective modes, however, have focused on isolated cores~\cite{guzman2019oscillation,zagorac2022schrodinger,chan2023boson,Asakawa2024CollectiveModes,salasnich2025collective,chavez2024linear} and do not account for the baryonic component present in a typical galaxy. This component can change the spectrum qualitatively. For instance, free translation gives the dipole mode of an isolated core zero frequency~\cite{chan2023boson}, whereas a baryonic potential gives this mode a finite frequency and shifts the collapse threshold. To our knowledge, the mode spectrum of a core with attractive self-interaction in a baryonic potential has not yet been computed; it is the subject of this paper.

In this study, we compute this spectrum in the potential of a static Plummer sphere and, in particular, discuss its point-mass limit. We map the stationary branches, extend the self-consistent Bogoliubov--de~Gennes (BdG) framework of Ref.~\cite{salasnich2025collective} to include the baryonic potential, and compare the numerical spectra with variational estimates. A compact baryonic component lowers the maximum core mass much more than an extended one of the same mass. As the core approaches this threshold, the breathing frequency falls to zero while the frequencies of the other modes rise, and the higher modes approach a hydrogen-like spectrum set by the total enclosed mass. In the rigid-shift picture, the dipole frequency is set by the overlap of the core and baryonic densities; treating the baryons as static is justified for this mode only when they are much heavier than the core, and a mobile point mass makes the frequency depend on the combined mass.

\section{Model}
The ULDM can be effectively described on galactic scales by the scalar wave function $\tilde{\Psi}$, which satisfies the following Gross-Pitaevskii-Poisson equations:
\begin{subequations}
\label{eqs: GPP dimensional}
\begin{align}
    & i \hbar \frac{\partial \tilde{\Psi}}{\partial \tilde{t}}= \left[-\frac{\hbar^2}{2 m} \Delta +g N|\tilde{\Psi}|^2 +m(\tilde{\Phi}_{DM}+\tilde{\Phi}_{b})\right]\tilde{\Psi}, \label{eq: GPP 1}\\
    & \Delta \tilde{\Phi}_{DM} = 4 \pi G \tilde{M}_{DM}|\tilde{\Psi}|^2,  \\
    & \tilde{\Phi}_{b}=-\frac{G \tilde{M}_b}{\sqrt{\tilde{r}^2+\tilde{b}_{pl}^2}}, \label{eq: plummer potential}
\end{align}
\end{subequations}
where $m$ is the boson mass, $N$ is the number of bosons, and $\tilde{M}_{DM}= Nm$ is the total mass of the dark matter in the solitonic core. The coupling $g=4 \pi a_s \hbar^2 /m$ quantifies local self-interaction through the s-wave scattering length $a_s$, where $a_s>0$ ($a_s<0$) corresponds to repulsive (attractive) self-interaction, and $a_s=0$ corresponds to fuzzy dark matter model. The terms $\tilde{\Phi}_{DM}$ and $\tilde{\Phi}_{b}$ represent the gravitational potential components from dark matter and baryonic matter, respectively. In this work, we consider baryonic matter as a static background, modeled by a Plummer sphere potential \eqref{eq: plummer potential}, where $\tilde{b}_{pl}$ is the Plummer radius, and $\tilde{M}_b$ is the total mass of baryonic matter. At $\tilde{b}_{pl}=0$, the Plummer model reduces to a point mass and describes a localized object like a supermassive black hole, actively studied in works \cite{banik2026boson, chavanis2019mass, DaviesMocz2020BlackHole, tan2025diversity,alvarez2026equilibrium, padilla2021core}.

For convenience, we introduce a characteristic mass $M_0$ and a characteristic length $R_0=\hbar^2/(G m^2 M_0)$. Letting dimensional quantities carry tildes, we introduce rescaled variables:
\begin{equation*}
    \bm{r}=\frac{\bm{\tilde{r}}}{R_0}, \,\, M_i=\frac{\tilde{M_i}}{M_0}, \,\, t=\Omega_0 \tilde{t}, \,\, \Psi=\frac{\tilde{\Psi}}{\Psi_0}, \,\, \Phi_i=\frac{\tilde{\Phi}}{\Phi_0}
\end{equation*}
with $\hbar \Omega_0 = m \Phi_0=\frac{\hbar^2}{m R_0^2} , \quad R_0^3 \Psi_0^2=1.$

This way, one transforms \eqref{eqs: GPP dimensional} into dimensionless form \skip{:}
{\begin{align}
    & i \frac{\partial \Psi}{\partial t}= \left[-\frac{1}{2} \Delta +4\pi A M_{DM}|\Psi|^2 +\Phi_{DM}+\Phi_{b}\right]\Psi, \label{eq: GPP 2}\\
    & \Delta \Phi_{DM} = 4 \pi  M_{DM}|\Psi|^2, \qquad \int|\Psi|^2\,d^3r=1, \nonumber\\
    & \Phi_{b}=-\frac{M_b}{\sqrt{r^2+b_{pl}^2}}. \nonumber
\end{align}
Equation~\eqref{eq: GPP 2} is invariant under $\mathbf r\to\lambda\mathbf r$, $t\to\lambda^2 t$, $M_i\to M_i/\lambda$, $A\to\lambda^2A$, $b_{pl}\to\lambda b_{pl}$, so the physical parameters are $AM_{DM}^2$, $M_b/M_{DM}$ and $b_{pl}M_{DM}$. In Figs.~1--2 we set $M_0=M_b$, and in Figs.~3--7 $M_0=M_{DM}$.

Here self-interaction is expressed through the dimensionless coefficient $A=a_s M_0/(R_0 m)$. So far we just exploited the scaling property of the GPP equation \cite{chavanis2014self}, and rewrote \eqref{eq: GPP 1} into dimensional form, suitable for numerical analysis. Due to the plethora of varying parameters, one could fix different sets: for fuzzy dark matter (FDM) without self-interaction $A=0$, it is natural to set $4 \pi M_{DM}=1$ \cite{chan2023boson}; while the work \cite{salasnich2025collective} uses $|A|=1$ to describe repulsive eigenmodes. In the presence of baryons, mass and distance can be set to their characteristic scales, taking $M_0=M_b$ or $R_0=b_{pl}$. Unless specified, we will use dimensionless units.

\begin{figure}[ht] 
   \centering   
   \includegraphics[width=1 \columnwidth ]{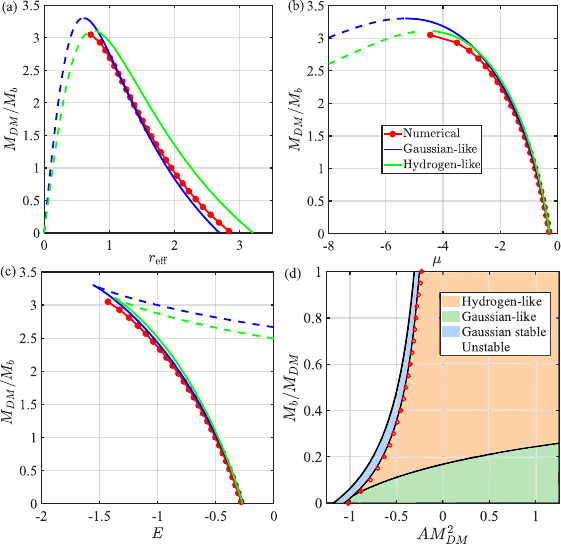}%
\caption{(a-c) Ground state parameters: averaged radius (a), chemical potential (b), and energy (c) for fixed attractive self-interaction $A=-0.1$, and Plummer radius $b_{pl}=1$ and varying mass of the ULDM core. Red dotted lines show the stable configuration, alongside results of the variational approach for Gaussian (blue lines) and Hydrogen-like (green lines) ansatz. Dotted lines denote unstable branches. (d) Allowed parameter space for stable solutions for the case of a point source, alongside the variational approach: red dots show the obtained numerical boundary; orange and green regions denote favourable Hydrogen-like and Gaussian-like distributions; within the blue region only the Gaussian ansatz is stable.}
\label{fig: example}
\end{figure} 

\section{Stationary solitonic core in external baryonic potential}

The system of equations \eqref{eqs: GPP dimensional} can be solved numerically, as will be further discussed in Sec.~\ref{Section: Excitation spectrum}. Alternatively, it can be addressed analytically using the variational approach, as investigated in  Refs.~\cite{chavanis2014self, chavanis2011mr1}. For that, we consider the two trial ULDM wavefunctions
\begin{equation} \label{eq: psi trial Gaus}
    \Psi_G= \frac{1}{\sqrt{\pi^{3/2} R(t)^3}} \exp{ \left( -\frac{r^2}{2 R(t)^2}  + i \beta(t) r^2\right)} 
\end{equation}

\begin{equation} \label{eq: psi trial H-like}
    \Psi_{H}= \frac{1}{\sqrt{ \pi R(t)^3}} \exp{ \left( -\frac{r}{R(t)}  + i \beta(t) r^2\right)}. 
\end{equation}
This transforms the original problem for the ULDM wavefunction $\Psi(\mathbf{r}, t)$ into a simpler problem of time evolution of the variational parameters $R(t)$ and $\beta(t)$. Effectively, this reduces the dynamics to a classical problem of the particle oscillation within the trap $U(R)$, where the optimal $R$ corresponds to the extremum of $U(R)$, while allowing time variation of $\beta$ and $R$ describes oscillations around this stationary state. 

The first Gaussian ansatz is often used in the literature \cite{salasnich2025collective,fetter1997variational,chavanis2011mr1,chavanis2014self} and allows for describing an isolated ULDM soliton in the absence of and with weak self-interaction \cite{chavanis2011mr1}. Importantly, it qualitatively captures the instability of the ground state for sufficiently attractive self-interaction, which corresponds to the absence of stationary states for $U(R)$. In this case $U(R)$ monotonically decreases as $R \to 0$, effectively describing collapse. The other ansatz $\Psi_H$, which we call hydrogen-like, is less common; the motivation, however, is that we expect it to be more realistic in the case of a dominating baryonic point-like distribution, since it is an exact solution for the ground state whenever nonlinearity, i.e., both DM self-gravity and self-interaction, can be ignored, and the baryonic potential has a Coulomb-like form. 


To decide which ansatz is more realistic, the one with lower energy $U(R)$ should be chosen. In Fig.~\ref{fig: example}(d) we compare them in the point mass limit, and indeed, for almost any self-interaction value ($A M_{DM}^2 \gtrsim -0.97$), with high enough baryonic mass, the hydrogen-like ansatz turns out favorable, especially around the critical attractive self-interaction, remarkably providing better quantitative agreement with numerical results (see red dots in Fig.~\ref{fig: example}(d)). Even for the case of an absent baryonic component, the critical mass prediction of the hydrogen-like ansatz provides a better estimate of the critical parameter, although the Gaussian ansatz is more energetically favorable. We note that such behavior persists under different parameters, as can be seen in Fig.~\ref{fig: example} and Fig.~\ref{fig:omega_Plummer}, which we attribute to a more qualitative similarity of the hydrogen-like profile to nearly unstable states (see further discussion in \ref{Appendix: Variational approach}).

\begin{figure}[ht] 
   \centering   
   \includegraphics[width=1 \columnwidth ]{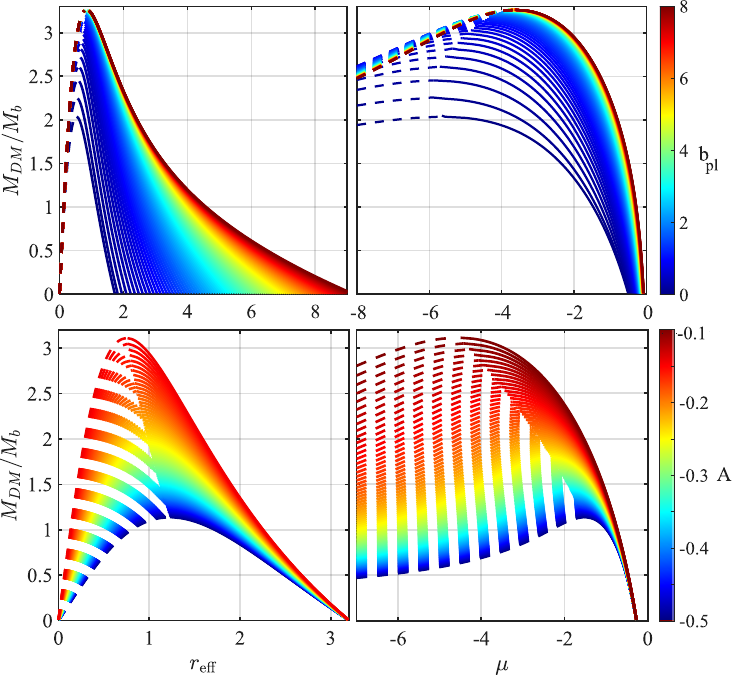}%
     
\caption{Mass-radius (left) and chemical potential-mass relation for varying parameters of the system: upper part for varying Plummer radius($b_pl$) and fixed interaction $A=-0.1$; lower part corresponds to varying attractive interaction and fixed Plummer radius $b_{pl}=1$. In dimension units, it also corresponds to fixed mass (upper) and radius (lower).  Obtained by a variational approach, using a hydrogen-like trial wavefunction \eqref{eq: psi trial H-like}. Dashed lines denote the unstable branch, solid lines the stable one.}
\label{fig: stationary varying} 
\end{figure} 

Despite these quantitative nuances, both variational approaches provide quite good qualitative agreement for ground state parameters such as the effective radius $\langle r^2 \rangle$ or the chemical potential, compared to numerical simulations, which can be seen in Fig.~\ref{fig: example}(a-c), for particular fixed parameters. Moreover, these tendencies are observed in general for other parameters in the weakly attractive or weakly repulsive regime: the hydrogen trial function usually overestimates the effective radius, while Gaussian results provide better agreement; both give a decent estimate of chemical potential, and closer to unstable parameters, the hydrogen-like profile usually matches better with numerics.

Fig.~\ref{fig: stationary varying} demonstrates the change of effective radius and chemical potential for varying parameters of the Plummer radius and attractive interaction, obtained from the variational approach. The characteristic behavior for the Plummer model matches qualitatively that of the point mass, extensively studied in \cite{banik2026boson, chavanis2019mass, DaviesMocz2020BlackHole, tan2025diversity,alvarez2026equilibrium, padilla2021core}. In the same manner, the effective radius of ULDM has an upper limitation, even at infinitesimal ULDM mass, that appears due to the trapping potential of the baryonic component, and decreases with higher ULDM mass and stronger attractive self-interaction. The higher Plummer radius leads to a weaker interaction, effectively corresponding to a black hole with smaller mass, which increases the effective ULDM size and restricts less possible core mass.

\section{Excitation spectrum}
\label{Section: Excitation spectrum}
Analysis of eigenmodes is important to determine the stability and thermal properties \cite{harko2012finite} of different kinds of ULDM, and extensive scenarios are studied in the literature. The proper self-consistent BdG approach is technically challenging due to the non-locality of gravity. Therefore, some works \cite{guzman2019oscillation, zagorac2022schrodinger, zagorac2023soliton, li2021oscillations, yavetz2022construction, galazo2024solitons, dmitriev2021instability} use other approaches i.e.: by finding spectra within an averaged potential and practically solving the local Schrödinger equation precisely; using the WKB approach; or straightforwardly solving time-dependent GPP simulations with seeded perturbations.  A proper linearization to determine the excitation spectrum was applied in the works \cite{chan2023boson} and \cite{salasnich2025collective} for fuzzy dark matter solitons and repulsive solitons, which is closest to our work. Self-consistent linear-stability (BdG) analyses have also been applied to other ULDM soliton configurations: ground and excited states with self-interaction~\cite{chavez2024linear}, multi-$\ell$ boson stars~\cite{nambo2023nonrelativistic}, rotating boson stars~\cite{zhou2026dynamical}, and nonrelativistic Proca stars formed by vector (spin-1) ULDM~\cite{nambo2026linear,diaz2026continuum}.




\begin{figure}[ht] 
   \centering   
   \includegraphics[width=1 \columnwidth ]{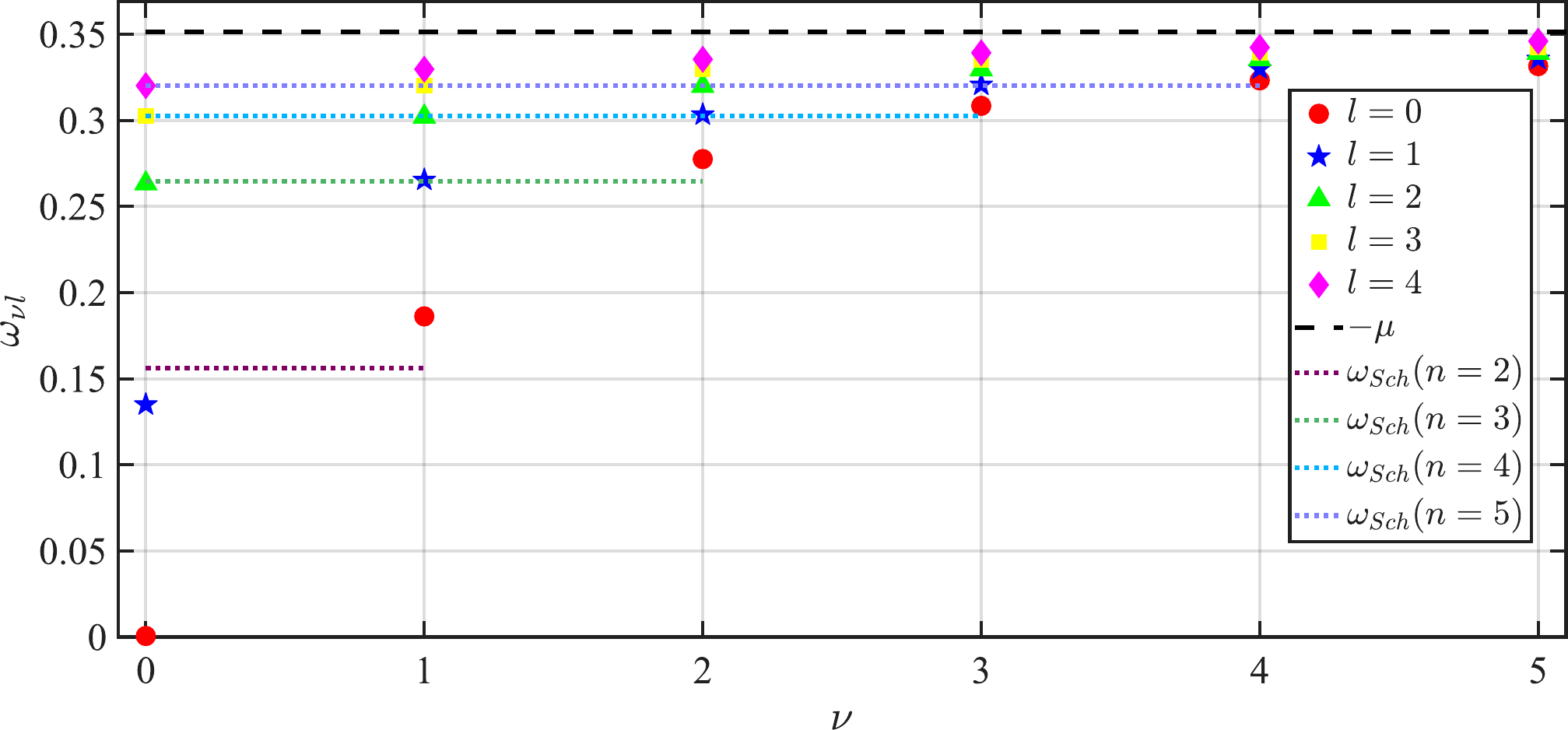}%
\caption{Eigenfrequencies, obtained numerically, for the Bogoliubov-de Gennes equations, for $M_b/M_{DM}=0.25$ for fuzzy dark matter, for different values of quantum numbers $\nu$ and $l$. Dotted lines denote levels with the same principal quantum number $n=1+\nu+l$, at their asymptotic value \eqref{eq: w_Sch}. The black dashed line denotes the chemical potential; above it there are no bound eigenstates.}\label{fig:example_omega}
\end{figure}

Applying the standard BdG approach to \eqref{eq: GPP 2} \cite{pitaevskii2016bose,salasnich2025collective}, and taking into account the spherical symmetry of the ground state, we can consider perturbations to the ground state $\psi_0(r)$ in the form of:
\begin{equation*}
    \delta \Psi= u_l(r) Y_{lm} (\theta,\phi) e^{-i \omega t} +v_l^*(r)Y_{lm}^*(\theta,\phi) e^{i \omega^* t}\, .
\end{equation*}
After linearization, we obtain the following BdG system:
\begin{align}
    &\hat{H}_l u_l +4 \pi A M_{DM} \psi_0^2 (u_l+v_l)+\hat{\chi} \left[ \psi_0 (u_l+v_l)\right]=\omega u_l \label{eq: BdG}
    \\ 
    &\hat{H}_l v_l +4 \pi A M_{DM} \psi_0^2 (u_l+v_l) +\hat{\chi} \left[ \psi_0 (u_l+v_l)\right]=-\omega v_l \, ,\nonumber
\end{align}
where $\hat{H}_{l}$
\begin{align*}
    &\hat{H}_l=-\mu-\frac{1}{2} \Delta+\Phi_{DM}(r)+4 \pi A M_{DM} \psi_0^2-\frac{M_b}{\sqrt{r^2+b_{pl}^2}}, \\
    &\Delta[f]=\frac{1}{r^2}\frac{d}{dr} \left(r^2 \frac{d f}{dr} \right)-\frac{l(l+1)}{r^2}f
\end{align*}
is a "Schrödinger" operator, which provides the stationary state $\hat{H}_0\psi_0(r)=0$, and
\begin{equation*}
    \hat{\chi} \left[f\right]=-4 \pi M_{DM} \int_0^{\infty} f(\xi)\psi_0(r) G_l(r,\xi) d \xi 
\end{equation*}
\begin{equation*}
G_l(r,\xi)=\frac{\xi}{2l+1}
\begin{cases}
\left(\dfrac{\xi}{r}\right)^{l+1}, & 0 \leq \xi \leq r, \\[1ex]
\left(\dfrac{r}{\xi}\right)^l, & r \leq \xi < \infty.
\end{cases}
\end{equation*}
Here, one can explicitly see the non-local nature in the term $\hat{\chi}$, which appears due to gravitational long-range interaction.  

To numerically solve BdG \eqref{eq: BdG}, we used mostly a finite difference approach. While it is quite sensitive to boundary conditions and requires using huge meshes, as noted in \cite{zagorac2022schrodinger, salasnich2025collective}, it provides fast convergence for the lowest modes, which we mainly cover in this work. An alternative method is to expand eigenfunctions within some finite basis, like the hydrogen atom, which was implemented in the work \cite{salasnich2025collective}. While it is effective for higher excited states, and most of the basis properly converges, we found it more time-consuming to obtain convergent lowest eigenmodes, but we used it to corroborate the finite difference approach. As additional verification, we have checked that our spectra agree for non-baryonic cases, studied in \cite{salasnich2025collective, chan2023boson}.

\begin{figure}[ht] 
   \centering   
   \includegraphics[width=1 \columnwidth ]{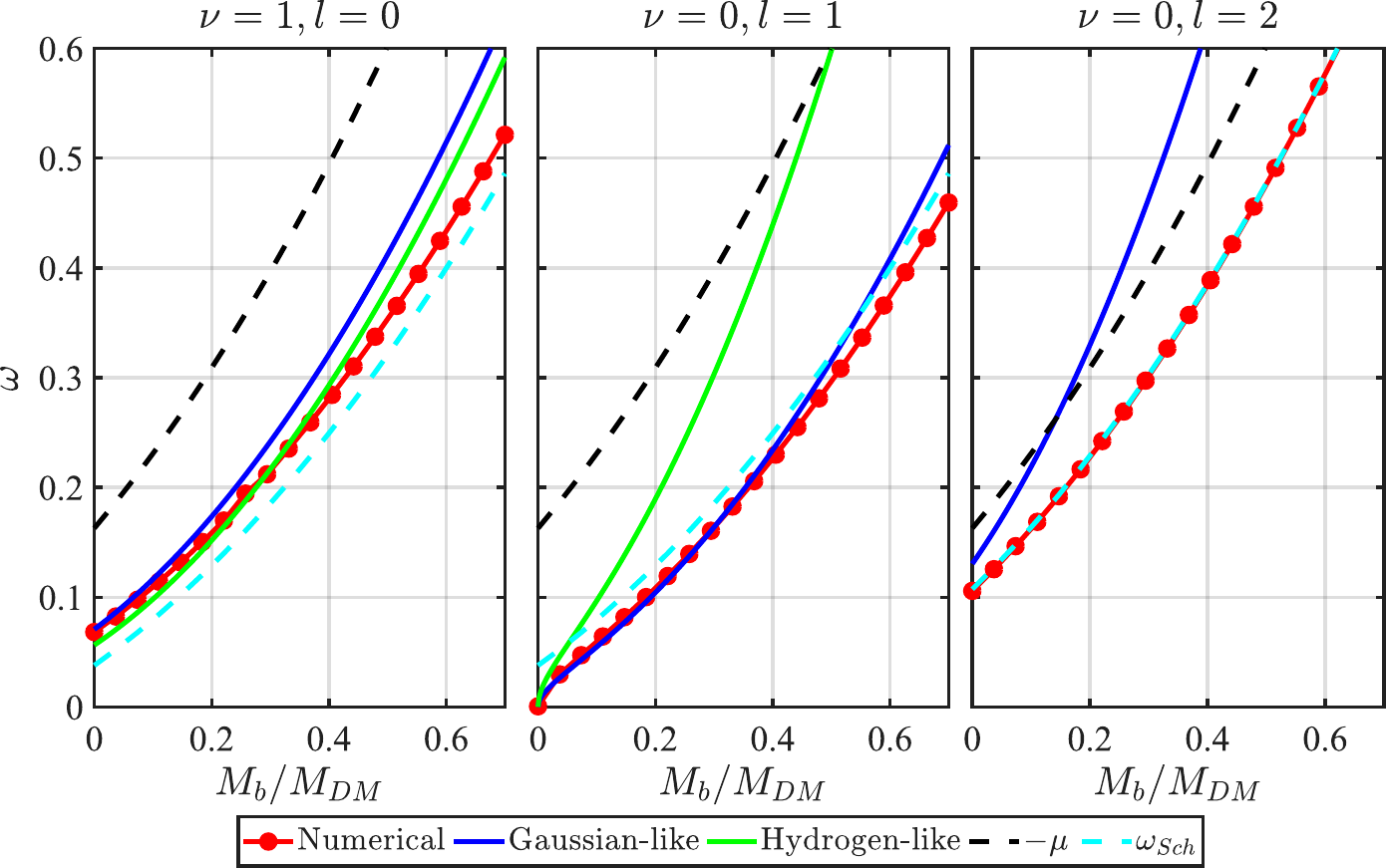}%
     
\caption{Eigenfrequencies of the fuzzy dark matter within a point baryonic mass, as a function of the baryonic-to-ULDM core mass ratio $M_b/M_{DM}$, for the lowest modes. Left to right: monopole, dipole, quadrupole modes. Blue and green lines denote results of the variational approach; the dashed cyan line is the asymptotic relation \eqref{eq: w_Sch}. } \label{fig: FDM varying}
\end{figure}

Firstly, we pay attention to the FDM case, with a point mass; in this case the spectrum depends only on a mass ratio $M_b /M_{DM}$, and the typical spectrum is shown in Fig.~\ref{fig:example_omega}. Far from the core the density is exponentially small, and the BdG equations reduce to a Schr\"odinger equation in the Coulomb potential of the total mass $M_{DM}+M_b$; the higher levels therefore approach the hydrogen-like values, which are degenerate in $l$ at fixed principal number $n=1+\nu+l$

\begin{equation} \label{eq: w_Sch}
    \omega_{Sch}=-\mu-\frac{(M_{DM}+M_b)^2}{2(1+\nu+l)^2}\, .
\end{equation}
Indeed, as one can see in Fig.~\ref{fig:example_omega}, the eigenfrequencies with the same principal number $n$ are lying quite close to these asymptotic estimates, and nearly degenerate, for $n \gtrsim 3$, by absolute value. As we will see, this is quite a general trend, also for attractive and weakly interacting cases. The different behavior happens in the highly repulsive case, where the system transitions into the Thomas-Fermi regime (TF); in this case, due to repulsion the system increases in size; therefore, higher excitations are more influenced by the bulk, compared to FDM.

Another interesting observation is eigen-frequency ordering within a shell of the same $n$; one could note that these nearly degenerate states satisfy the following property: the state with higher angular momentum $l$ has lower frequency ($\omega_{\nu,l}>\omega_{\nu-1,l+1}$). While it is rather an empirical statement, which is satisfied within our precision, it seems to work for all parameters of the Plummer sphere potential, for absent or repulsive self-interaction, and is violated only at high enough attractive self-interaction (a basic example is the monopole mode, which turns zero at the critical attraction; also see Fig.~\ref{fig: higher modes}). In the work \cite{baumgartner1985order}, it was proved for the Schrödinger equation of a single particle within a spherically symmetric trap $V(r)$ that the ordering $\omega_{\nu,l} \gtrless \omega_{\nu-1,l+1}$ is defined by the sign of $\Delta V(r) \gtrless 0$, and the Coulomb potential presents a marginal case. This fact corroborates our observations; for example, considering the "Schrodinger" limit of the BdG system, in the fashion of \cite{zagorac2022schrodinger, yavetz2022construction}, where \eqref{eq: BdG} would reduce to the following eigenvalue problem $\hat{H}_l u_l =\omega u_l$; and in the FDM case $V(r)=\Phi_{DM}+\Phi_{b}$, therefore its Laplacian is strictly positive, which proves such ordering within the same $n$, within this approximation. The proper complete BdG proof requires separate treatment. 

\begin{figure}[ht] 
   \centering   
   \includegraphics[width=1 \columnwidth ]{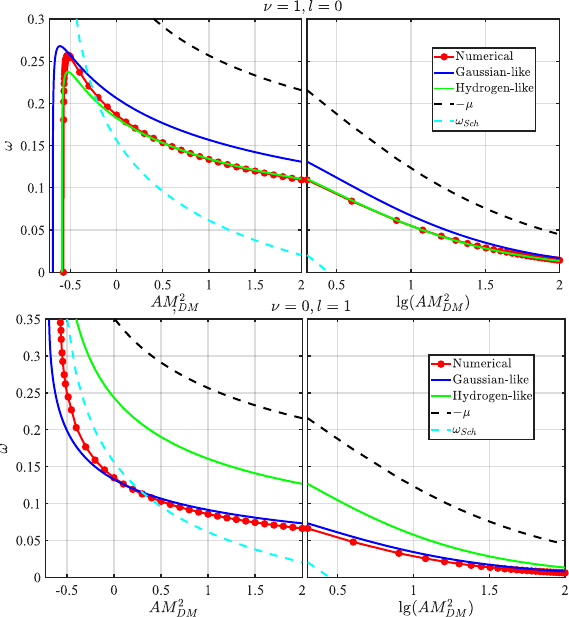}%
\caption{Monopole (upper) and dipole (lower) mode dependence on self-interaction $A M_{DM}^2$, for point baryonic mass $M_b/M_{DM}=0.25$. The left side show attractive and weakly repulsive case, right side strongly repulsive. Note the semi-logarithmic scale for the strongly repulsive regime.}\label{fig:omega_n2}
\end{figure}

In Fig.~\ref{fig: FDM varying} we demonstrate the eigenfrequency dependence on the $M_b/M_{DM}$ ratio for the lowest modes, alongside different approximations: variational (see Appendix \ref{Appendix: Variational approach}) and asymptotic expression \eqref{eq: w_Sch}. Within the given range, all estimates provide a good approximation for the monopole mode. The dipole mode, which turns non-zero with baryonic potential, is effectively captured by the Gaussian ansatz, while the hydrogen ansatz works poorly. And the quadrupole mode is almost indistinguishable from \eqref{eq: w_Sch}. 

For the attractive and weakly repulsive self-interaction, trends are a little bit different: see the examples of the point mass Fig.~\ref{fig:omega_n2} and the Plummer distribution Figs.~\ref{fig:omega_Plummer}-\ref{fig: higher modes}. The monopole and dipole modes are not so well captured by \eqref{eq: w_Sch}, as in the FDM case. For the monopole mode, both variational approaches work well; the hydrogen-like is a bit optimal for the compact point mass (Fig.~\ref{fig:omega_n2}), whereas the Gaussian is better in the less localized case (Figs.~\ref{fig:omega_Plummer}), in agreement with Fig.~\ref{fig: example}(d). At the attractive interaction threshold, the breathing eigenfrequency tends to zero, while other frequencies rise, which is rather explained by the cuspy growth of chemical potential \eqref{eq: w_Sch}. The dipole mode is consistently captured by the Gaussian ansatz. In the strongly repulsive case, as we explained, the eigenfrequencies are no longer described by \eqref{eq: w_Sch}; their behavior saturates to TF values. The good estimate of "strong repulsion" is when \eqref{eq: w_Sch} turns zero, as can be seen in Fig.~\ref{fig: higher modes}; however, it depends on $n$, and higher modes enter the TF regime at higher repulsion. 

Therefore, we can conclude that for attractive and weakly repulsive interactions, in terms of frequencies, only monopole and dipole modes need special attention, which can be captured by a variational approach: the Gaussian ansatz is more suitable to describe the dipole mode and monopole mode at vanishing baryonic component, while the hydrogen-like trial density is good to describe the monopole mode, around the unstable threshold and for compact baryonic mass. Other modes at good precision, described by an asymptotic expression. 

\begin{figure}[ht] 
   \centering   
   \includegraphics[width=1 \columnwidth ]{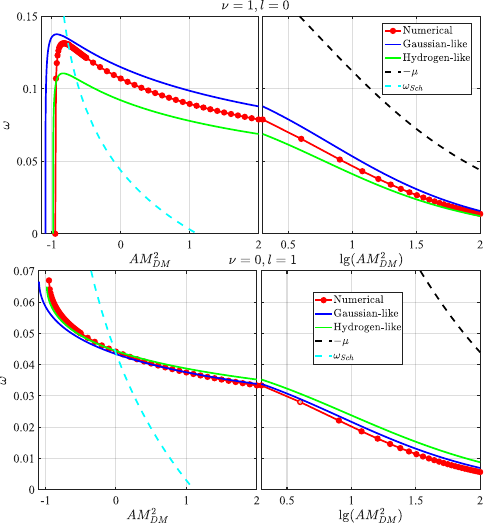}%
\caption{Monopole (upper) and dipole (lower) mode dependence on self-interaction $A M_{DM}^2$, for a Plummer sphere, with $b_{pl}=3$ and $M_b/M_{DM}=0.25$. The left side shows the attractive and weakly repulsive case; the right side --strongly repulsive. Note the semi-logarithmic scale for the strongly repulsive regime.} \label{fig:omega_Plummer}
\end{figure}


\subsection{Dipole mode and mobile baryons} \label{sec:dipole_mobile}

\begin{figure}[ht] 
   \centering   
   \includegraphics[width=1 \columnwidth ]{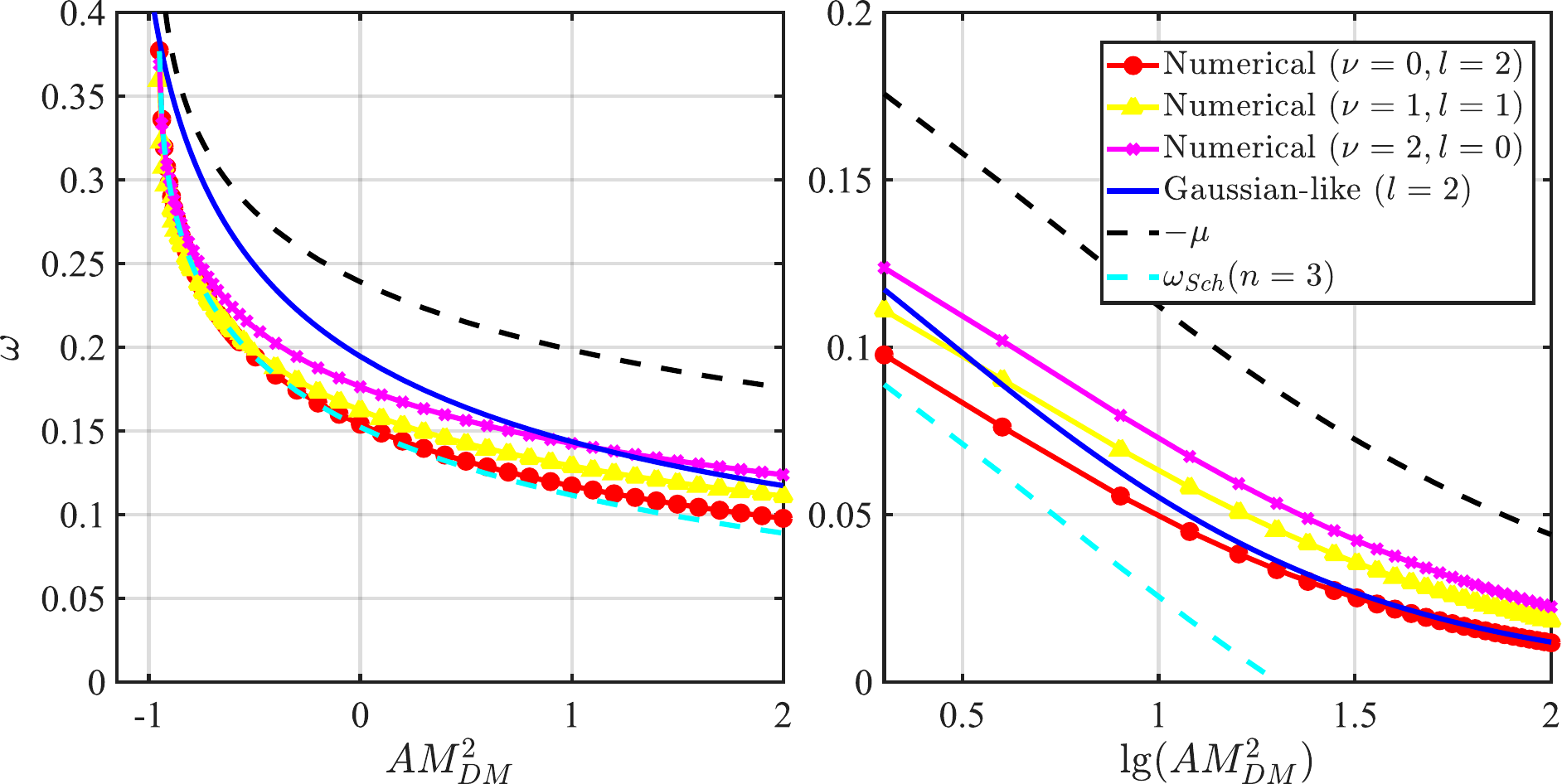}%
\caption{$n=3$ modes dependence for varying $A M_{DM}^2$, for Plummer sphere, with $b_{pl}=3$ and $M_b/M_{DM}=0.25$. The left side shows attractive and weakly repulsive case, right side shows the strongly repulsive. Note the semi-logarithmic scale for the strongly repulsive regime.} \label{fig: higher modes}
\end{figure}

Without baryons the dipole sector contains a zero mode: a rigid translation of the core costs no energy~\cite{chan2023boson}. Our solver gives $\omega \sim 0.001 \mu $ at $M_b=0$, which measures the numerical accuracy of the spectra. A static baryonic potential breaks translation invariance and gives this mode a finite frequency.
A realistic baryonic component, however, is itself pulled by the displaced core. For a point mass at the center, a perturbation $\delta\Phi_{DM}$ exerts the force $-M_b\nabla\delta\Phi_{DM}$ at $r=0$. Near the origin the multipole component $l$ of $\delta\Phi_{DM}$ behaves as $r^l$, because $G_l(r,\xi)\propto r^l$ for $r<\xi$. Its gradient at $r=0$ therefore vanishes for $l=0$ and $l\ge2$ and is finite only for $l=1$. Treating a point mass as static is thus exact at linear order in every multipole sector except the dipole one.

\paragraph*{Rigid estimate.} To see how large the error in the dipole sector is, we treat the core and the baryons as rigid bodies with normalized densities $\rho_0(r)$ and $\hat\rho_b(r)$, displaced by a small vector $\mathbf{d}$ relative to each other. For a Plummer sphere $\hat\rho_b(r)=3/(4\pi b_{pl}^3)\,(1+r^2/b_{pl}^2)^{-5/2}$, and for a point mass $\hat\rho_b(\mathbf{r})=\delta(\mathbf{r})$. A rigid shift leaves the kinetic, self-interaction and self-gravity energies of the core unchanged, so only the mutual gravitational energy depends on $\mathbf{d}$:
\begin{equation*}
W(\mathbf{d})=-M_{DM}M_b\int\!\!\int\frac{\rho_0(\mathbf{r})\,\hat\rho_b(\mathbf{r}')}{|\mathbf{r}-\mathbf{r}'+\mathbf{d}|}\,d^3r\,d^3r' .
\end{equation*}
The term linear in $\mathbf{d}$ vanishes by symmetry. In the quadratic term both densities are spherical, so each second derivative $\partial_i\partial_j$ of $1/|\mathbf{s}|$ can be replaced by $\tfrac13\delta_{ij}\nabla^2$, and $\nabla^2(1/s)=-4\pi\delta(\mathbf{s})$. This gives $W=W_0+\tfrac12 K d^2$ with the stiffness
\begin{equation}
K=\frac{4\pi}{3}\,M_{DM}M_b\int\rho_0\,\hat\rho_b\,d^3r ,
\label{eq:K_overlap}
\end{equation}
which is proportional to the overlap of the two density profiles.

If the baryons are held fixed, the core obeys $M_{DM}\ddot{\mathbf{d}}=-K\mathbf{d}$ and oscillates with
\begin{equation}
\omega_s^2=\frac{K}{M_{DM}}=\frac{4\pi}{3}\,M_b\int\rho_0\,\hat\rho_b\,d^3r .
\label{eq:ws}
\end{equation}
For a Plummer sphere Eq.~\eqref{eq:ws} reproduces the variational result of the Appendix, and for a point mass it reduces to $\omega_s^2=\tfrac{4\pi}{3}M_b\rho_0(0)$. If the baryons are free to move, the core and the baryons at positions $\mathbf{X}_c$ and $\mathbf{X}_b$ obey
\begin{equation*}
M_{DM}\ddot{\mathbf{X}}_c=-K\mathbf{d},\qquad M_b\ddot{\mathbf{X}}_b=K\mathbf{d},\qquad \mathbf{d}=\mathbf{X}_c-\mathbf{X}_b .
\end{equation*}
The sum of the two equations shows that the center of mass moves freely, so a zero mode reappears, now describing a translation of the whole system. Their difference gives $\ddot{\mathbf{d}}=-K\,(M_{DM}^{-1}+M_b^{-1})\,\mathbf{d}$, and with Eq.~\eqref{eq:K_overlap}
\begin{equation}
\omega_m^2=\frac{4\pi}{3}\,\big(M_{DM}+M_b\big)\int\rho_0\,\hat\rho_b\,d^3r .
\label{eq:wm}
\end{equation}
The static frequency~\eqref{eq:ws} contains only the baryonic mass; the mobile frequency~\eqref{eq:wm} contains the total mass, because both bodies accelerate toward each other. Equation~\eqref{eq:wm} stays finite as $M_b\to0$: for a point mass it tends to $\tfrac{4\pi}{3}M_{DM}\rho_0(0)$, the squared frequency of a test mass in the harmonic potential $\Phi_{DM}\simeq\Phi_{DM}(0)+\tfrac{2\pi}{3}M_{DM}\rho_0(0)\,r^2$ at the center of the core. The ratio $\omega_m^2/\omega_s^2=1+M_{DM}/M_b$ shows that the static dipole frequencies are the physical ones only for $M_b\gg M_{DM}$. For $M_b/M_{DM}=0.25$, the rigid estimate raises them by a factor of $\sqrt5$.

{\color{black} The rigid approach neglects the deformation of the core. For a point mass the motion of the black hole can be included in the BdG problem exactly at linear order. The black hole at position $\mathbf{X}(t)$ obeys $\ddot{\mathbf{X}}=-\nabla\Phi_{DM}(\mathbf{X})$; its acceleration does not depend on $M_b$. We transform Eq.~\eqref{eq: GPP 2} to the rest frame of the black hole, $\mathbf{r}'=\mathbf{r}-\mathbf{X}(t)$, with
\begin{equation*}
\Psi(\mathbf{r},t)=\Psi'(\mathbf{r}',t)\,\exp\!\Big[i\,\dot{\mathbf{X}}\cdot\mathbf{r}'+\frac{i}{2}\int^t\dot{\mathbf{X}}^2\,dt'\Big].
\end{equation*}
Substitution shows that $\Psi'$ obeys Eq.~\eqref{eq: GPP 2} with the baryonic potential $-M_b/r'$ fixed at the origin and one additional term, the inertial potential $\ddot{\mathbf{X}}\cdot\mathbf{r}'$. In the ground state $\ddot{\mathbf{X}}=0$ by symmetry, so $\psi_0$ is unchanged. To linear order $\ddot{\mathbf{X}}=-\nabla\delta\Phi_{DM}|_{r=0}$, which vanishes for all multipoles except $l=1$; the BdG equations for $l\neq1$ are therefore unchanged. For $l=1$, $m=0$, the perturbed potential is $\delta\Phi_{DM}=\delta\Phi_1(r)Y_{10}$ with $\delta\Phi_1(r)=-4\pi M_{DM}\int_0^\infty\psi_0(\xi)[u_1(\xi)+v_1(\xi)]\,G_1(r,\xi)\,d\xi$, so that $\hat\chi[\psi_0(u_1+v_1)]=\psi_0\,\delta\Phi_1$. Since $G_1(r,\xi)=r/3$ for $\xi>r$, near the origin $\delta\Phi_1\simeq-\tfrac{4\pi M_{DM}}{3}\,r\int_0^\infty\psi_0(u_1+v_1)\,d\xi$, and $rY_{10}\propto z$ makes this a uniform field along $z$. The inertial potential is minus this uniform field, so both $l=1$ BdG equations acquire the term
\begin{equation*}
\frac{4\pi M_{DM}}{3}\,r\,\psi_0(r)\int_0^\infty\psi_0(\xi)\big[u_1(\xi)+v_1(\xi)\big]\,d\xi .
\end{equation*}
Combined with $\hat\chi$, it amounts to replacing $G_1$ by $G_1-r/3$:
\begin{equation*}
\tilde G_1(r,\xi)=
\begin{cases}
\dfrac{1}{3}\left(\dfrac{\xi^3}{r^2}-r\right), & 0\le\xi\le r,\\[1ex]
0, & r<\xi<\infty .
\end{cases}
\end{equation*}
The modes with $m=\pm1$ follow by rotational symmetry. A freely falling black hole does not feel a uniform field, so in its frame only the nonuniform part of the perturbed potential acts on the core. The black-hole mass does not enter $\tilde G_1$; it enters only through the static potential $-M_b/r$. Three checks are available. With the rigid-shift ansatz, the core in this frame obeys $\ddot d=-\tfrac{4\pi}{3}M_b\rho_0(0)\,d-\ddot X$ with $\ddot X=\tfrac{4\pi}{3}M_{DM}\rho_0(0)\,d$, which reproduces Eq.~\eqref{eq:wm}. For $M_b\to0$ the lowest dipole frequency must remain finite. For $M_b\gg M_{DM}$ the inertial term, which does not depend on $M_b$, becomes small compared with the static restoring force, which grows with $M_b$, and the static spectrum is recovered. An extended stellar component has no single rest frame and would need its own dynamical response. 
}

\section{Conclusions}
Attractive self-interaction and baryons both pull an ultralight dark matter core inward, and together they decide when it collapses. Our calculations show how this appears in the oscillations of the core. As the core approaches the collapse threshold set by its baryonic environment, its breathing oscillation slows down and stops. Baryons also anchor the core, so the dipole mode, a sideways oscillation that costs no energy in an isolated core, acquires a finite frequency set by how strongly the core and the baryons overlap. When the baryons can move, as a central black hole does, this frequency depends on the total mass of the pair rather than on the baryonic mass alone, so treating baryons as fixed is reliable only when they outweigh the core. \textcolor{black}{A moving black hole can be included exactly through a small change to the dipole equations.}

The oscillation spectrum thus carries information about both the proximity of a core to collapse and its baryonic environment. Whether cores inferred from galactic data lie close to collapse, how stars respond to core oscillations, and whether the predicted periods leave observable traces in dwarf galaxies remain open questions.

\section*{Acknowledgements}
The work of A.C. was support by the Swiss National Science Foundation through the Ukrainian-Swiss Joint research project "Cosmic waltz of baryonic and ultralight dark matter: interaction and dynamical interplay" (grant No. IZURZ2-224972). K.K. acknowledges funding by the Deutsche Forschungsgemeinschaft (DFG, German Research Foundation) under Germany’s Excellence Strategy—EXC 2123 QuantumFrontiers—390837967. L.S. is partially supported by the Project “Frontiere Quantistiche”
(Dipartimenti di Eccellenza) of the Italian Ministry of University and
Research and by “Iniziativa Specifica Quantum” of INFN.

\begin{appendix}
\section{Variational approach} \label{Appendix: Variational approach} 
\subsubsection{Monopole mode}
For a Gaussian trial function the effective Lagrangian is
\begin{equation*}
    L=\tfrac32\dot\beta R^2+3\beta^2R^2+U_G(R),
\end{equation*}
where the first two terms come from the phase $\beta r^2$ and have the coefficients $\langle r^2\rangle$ and $2\langle r^2\rangle$, with $\langle r^2\rangle=3R^2/2$. The effective potential is
\begin{equation*}
    U_G(R)=\frac{3}{4R^2}+\frac{M_{DM}}{\sqrt{2\pi}}\left(\frac{A}{R^3}-\frac{1}{R}\right)-\frac{M_b}{R}\,f_G\!\left(\frac{b_{pl}^2}{R^2}\right).
\end{equation*}
The stationary radius $R_0$ solves $\partial_RU_G=0$, and the breathing frequency is $\omega_{\rm br}^2=\tfrac23\,\partial_R^2U_G|_{R=R_0}$. The corresponding chemical potential is
\begin{equation*}
    \mu_G(R)=\frac{3}{4R^2}+\frac{2M_{DM}}{\sqrt{2\pi}}\left(\frac{A}{R^3}-\frac{1}{R}\right)-\frac{M_b}{R}\,f_G\!\left(\frac{b_{pl}^2}{R^2}\right),
\end{equation*}
where the function $f_G(s)$ will be introduced below.
For the hydrogen-like trial function $\langle r^2\rangle=3R^2$, so that
\begin{equation*}
    L=3\dot\beta R^2+6\beta^2R^2+U_H(R),
\end{equation*}
\begin{equation*}
    U_H(R)=\frac{1}{2R^2}+\frac{M_{DM}}{4}\left(\frac{A}{R^3}-\frac{5}{4R}\right)-\frac{M_b}{R}\,f_H\!\left(\frac{b_{pl}^2}{R^2}\right),
\end{equation*}
with $\omega_{\rm br}^2=\tfrac13\,\partial_R^2U_H|_{R=R_0}$ and
\begin{equation*}
    \mu_H(R)=\frac{1}{2R^2}+\frac{M_{DM}}{2}\left(\frac{A}{R^3}-\frac{5}{4R}\right)-\frac{M_b}{R}\,f_H\!\left(\frac{b_{pl}^2}{R^2}\right).
\end{equation*}

The last term in each expression is the interaction energy with the Plummer sphere, $-M_b\langle(r^2+b_{pl}^2)^{-1/2}\rangle$. Writing $r=Ru$ shows that it depends on $R$ and $b_{pl}$ only through $s=b_{pl}^2/R^2$, via the dimensionless functions
\begin{align*}
    f_G(s)&=\frac{4}{\sqrt\pi}\int_0^\infty\frac{e^{-u^2}u^2}{\sqrt{u^2+s}}\,du\\
    &=\frac{s\,e^{s/2}}{\sqrt\pi}\left[K_1\!\left(\tfrac{s}{2}\right)-K_0\!\left(\tfrac{s}{2}\right)\right],\\
    f_H(s)&=4\int_0^\infty\frac{e^{-2u}u^2}{\sqrt{u^2+s}}\,du\\
    &=\pi\sqrt s\left[\mathbf H_1(z)-Y_1(z)-z\big(\mathbf H_0(z)-Y_0(z)\big)\right],
\end{align*}
with $z=2\sqrt s$. Here $K_\nu$ is the modified Bessel function of the second kind, $Y_\nu$ the Bessel function of the second kind, and $\mathbf H_\nu$ the Struve function. For a point mass ($s\to0$), $f_G(0)=2/\sqrt\pi$ and $f_H(0)=1$, and the baryonic term becomes Coulomb-like. For a core much smaller than the Plummer sphere ($s\gg1$), $f_G\simeq s^{-1/2}-\tfrac34 s^{-3/2}$ and $f_H\simeq s^{-1/2}-\tfrac32 s^{-3/2}$, so the baryonic term tends to $-M_b/b_{pl}+M_b\langle r^2\rangle/(2b_{pl}^3)$, the energy of the core in the harmonic center of the Plummer potential.

\subsubsection{Dipole mode}
As is known, for the case with a harmonic trap \cite{pitaevskii2016bose} (Kohn mode), and without a trap \cite{chan2023boson}, the dipole mode represents the motion of the system's center of mass. Therefore, it is natural to introduce the following ansatz for the variational Lagrangian:
\begin{equation*}
    \psi=\sqrt{\rho_0(x,y,z-z_0(t)}e^{i \alpha(t) z}
\end{equation*}
After integrating out, and assuming that $\rho_0=\rho_0(r)$ is spherically symmetric, and solving the Euler-Lagrange equation, one would obtain the following frequency for the Plummer distribution:
\begin{equation} \label{eq: dipole fr}
    \omega_s^2= 4 \pi M_b b_{pl}^2\int_0^{\infty} \frac{\rho_0(u) u^2}{(b_{pl}^2+u^2)^{2.5}} du    
\end{equation}
In the case of point baryonic matter: $b_{pl} \rightarrow 0$, the integral simplifies to $\omega_s = \sqrt{4 \pi/3  M_b \rho(0)}$, which effectively corresponds to a gravitational potential inside a homogeneous sphere with peak density as in ULDM. Naturally, at $M_b=0$, the dipole frequency is zero, in agreement with BdG. It is also in agreement with the limit of a huge Plummer sphere radius ($b_{pl} \gg R_0$), which effectively reduces to a harmonic trap and $\omega_s=\sqrt{M_b/b_{pl}^3}$. In other cases, however, the eigenmode motion is more involved and does not represent a simple shift; thus \eqref{eq: dipole fr} is only an approximation.

\subsubsection{Surface excitation}
To describe higher surface excitations, one could try to implement the following ansatz for the density and phase:
\begin{align*}
    &\rho= \frac{1}{\pi^{1.5} R^3} \exp \left(-\frac{r^2}{R^2} \right) \left[1+\gamma r^l P_l (\cos(\theta))\right] \\
    &\phi=\beta r^2+\alpha r^l P_l (\cos(\theta))
\end{align*}
Here $R$, $\alpha$, $\gamma$ $\beta$ are time-dependent parameters; after integration one would obtain \revisionK{the} following Lagrangian:
\begin{align*}
    &L=3/2 \dot{\beta} +3 \beta^2 R^2 +\dot{\alpha}\gamma R^{2l} \frac{\Gamma(l+0.5)}{\Gamma(0.5)}  \\
     &+ \gamma^2 R^{2l}\frac{\Gamma(l+0.5)}{\Gamma(0.5)} \left[\frac{l}{4 R^2} +\frac{M_{DM}}{\sqrt{2 \pi} 2^l} \left(\frac{A}{R^3}-\frac{1}{(2l+1)R} \right)\right] \\
     \\ &+l \alpha^2 R^{2l-2} \frac{\Gamma(l+0.5)}{\Gamma(0.5)}+U_{eff}(R)+O(\alpha^3)
\end{align*}

One could show that the stationary solution of the given Lagrangian corresponds to $R=R_0 \neq 0$, while other trial parameters are zero. Thus, for small excitation, all cubic terms can be ignored. Then one would get decoupled equations for each excitation type. (Similarly, one could consider the superposition of all possible $l$-modes, and they would be decoupled.) Solving them, one gets the following frequency (here $R_0$ is the stationary radius):
\begin{equation*}
    \omega_l^2=\frac{l}{R_0^2} \left[\frac{l}{R_0^2} +\frac{M_{DM}}{\sqrt{2 \pi} 2^{l-2}} \left(\frac{A}{R_0^3}-\frac{1}{(2l+1)R_0} \right)\right]
\end{equation*}
Remarkably, this particular approach with a Gaussian density envelope provides the same value for the dipolar mode as the previous trial function, providing the correct limit at $M_b \to 0$. We note that other simple envelopes, like the Hydrogen case, do not provide such agreement for the dipole mode; thus, we abstained from their consideration. 

This ansatz is also an exact solution in the Thomas-Fermi limit for a spherically harmonic trap \cite{pitaevskii2016bose}, and also works for lowest modes in anisotropic cases, which explains why it matches better with BdG numerics only deep in the TF regime Fig.~\ref{fig: higher modes}.

\subsubsection{Critical attractive self-interaction}
For a point mass, the analysis considerably simplifies, and one could derive the following analytical limitation for attractive self-interaction for both trial functions:
\begin{align*}
   & \textrm{Gaussian-like:} \quad |A| M_{DM} ( M_{DM}+2 \sqrt{2} M_b) \leq \frac{3 \pi}{8} \\
   & \textrm{Hydrogen-like:} \quad  |A| M_{DM} ( M_{DM}+3.2 M_b) \leq \frac{16}{15}
\end{align*}
Note that the hydrogen-like profile provides stricter limitations on the parameter space, quite close to numerical results, as mentioned in the main text, even when it is not energetically favorable, as for $M_b \lesssim 0.03 M_{DM}$ (Fig.~\ref{fig: example}). For example, at $M_b=0$, the critical masses of ULDM cores, in units of mass $\frac{\hbar}{\sqrt{m G |a_s|}}$, are next: for Gaussian $M_{cr} \approx 1.085$, for hydrogen-like $M_{cr} \approx 1.032$, while numerical $M_{cr} \approx 1.012$ (in agreement with \cite{chavanis2011mr2, chavanis2019mass}). 

Also, it is interesting to compare results for laboratory condensates with attractive interaction in a harmonic trap \cite{parola1998structure, ueda1998macroscopic,donley2001dynamics}. Here the critical number of atoms, in unit of $N_{cr}=N |a_s|/a_{h}$, are next: for Gaussian $N_{cr} \approx 0.671$, for hydrogen-like $N_{cr} \approx 0.542$, and numerical $N_{cr} \approx 0.575$ \cite{ruprecht1995time}. Again, the exponential provides a closer estimate for a critical mass.

Lastly, we denote the used $\psi_H$ trial density in technical terms is easy to analyse in the case of a point mass. An alternative trial density like the one suggested in the recent work \cite{banik2026boson}, of the "combined" form  $\rho\sim e^{-r^2/R^2-2 \beta r/R}$, is more technically involved. 

\end{appendix}

\bibliography{Ref}

\end{document}